\documentclass[11pt]{article}
\usepackage[margin=3cm]{geometry}

\usepackage{lmodern}
\usepackage{amssymb,amsmath}
\usepackage{bm} %
\usepackage{booktabs} %
\usepackage{array}
\usepackage{latexsym}
\usepackage{graphicx}
\usepackage{color}
\usepackage{datetime}
\usepackage[nosort]{cite}
\usepackage{verbatim}
\usepackage{enumerate}
\usepackage{enumitem}
\usepackage{chngpage} %
\usepackage{mathrsfs}
\usepackage{euscript}
\usepackage{psfrag}
\usepackage{bbold}

\usepackage{mciteplus}

\usepackage[colorlinks=true,      linkcolor=blue,      urlcolor=blue,
filecolor=blue,      citecolor=blue,       pdfstartview=FitH,
pdfpagemode=UseNone,      bookmarksopen=true]{hyperref}  %
\usepackage[all]{hypcap}     %

\usepackage{tensor}
\usepackage{physics}
\usepackage{tikz}
\usepackage{mathtools}
\usepackage[normalem]{ulem}

\numberwithin{equation}{section} %

\definecolor{cardinal}{rgb}{0.6,0,0}
\definecolor{darkgreen}{rgb}{0,0.4,0}
\definecolor{golden}{rgb}{0.92, 0.7, 0}
\definecolor{midnight}{rgb}{0, 0, 0.5}
\definecolor{darkblue}{rgb}{0, 0, 0.7}
\definecolor{darkred}{rgb}{0.6, 0, 0}
\definecolor{purple}{rgb}{0.5, 0, 0.5}

\newcommand{\corr}[1]{\ensuremath{\left\langle #1 \right\rangle}}
\newcommand{\lag}{\ensuremath{\mathcal{L}}}

\renewcommand{\digamma}{\ensuremath{\psi^{(0)}}}

\newcommand{\Odt}{\ensuremath{\mathcal{O}_4^{\text{d.t}}}}
\newcommand{\Osp}{\ensuremath{\mathcal{O}_4}} %
\newcommand{\Oqinv}{\ensuremath{\mathcal{Q}}}
\newcommand{\Osemi}{\ensuremath{\mathcal{S}}}
\newcommand{\Olong}{\ensuremath{\mathcal{D}}}

\newcommand{\Oquarter}{\ensuremath{\mathcal{O}_{1/4}}}
\newcommand{\barOquarter}{\ensuremath{\bar{\mathcal{O}}_{1/4}}}

\newcommand{\Ohalf}{\ensuremath{\mathcal{O}_{1/2}}}
\newcommand{\barOhalf}{\ensuremath{\bar{\mathcal{O}}_{1/2}}}

\newcommand{\OX}[1]{\ensuremath{\mathcal{O}_{#1}^{X}}}
\newcommand{\OY}[1]{\ensuremath{\mathcal{O}_{#1}^{Y}}}
\newcommand{\OZ}[1]{\ensuremath{\mathcal{O}_{#1}^{Z}}}
\newcommand{\barOX}[1]{\ensuremath{\bar{\mathcal{O}}_{#1}^{X}}}
\newcommand{\barOY}[1]{\ensuremath{\bar{\mathcal{O}}_{#1}^{Y}}}
\newcommand{\barOZ}[1]{\ensuremath{\bar{\mathcal{O}}_{#1}^{Z}}}

\title{Four-point functions with quarter-BPS operators in N=4 SYM}

\allowdisplaybreaks
\begin{document}

\hfill
	\vspace{18pt}
	\begin{center}
		{\Large 
		\textbf{ Four-point functions with quarter-BPS operators \\ in $\mathcal{N}=4$ SYM }}
	\end{center}

	\vspace{8pt}
	\begin{center}
		{\textsl{Stefano Giusto$^{\,a, b}$, Anthony Houppe$^{\,c}$, and Rodolfo Russo$^{\,d}$}}
		
		\vspace{1cm}
		
		\textit{\small ${}^a$Dipartimento di Fisica,  Universit\`a di Genova, Via Dodecaneso 33, 16146, Genoa, Italy.} \\  \vspace{6pt}
		
		\textit{\small ${}^b$I.N.F.N. Sezione di Genova,
			Via Dodecaneso 33, 16146, Genoa, Italy.}\\
		\vspace{6pt}

		\textit{\small ${}^c$Institut für Theoretische Physik, ETH Zürich,
Wolfgang-Pauli-Strasse 27, 8093 Zürich, Switzerland}\\
		\vspace{6pt}
		
		\textit{\small ${}^d$Centre for Theoretical Physics, Department of Physics and Astronomy,\\
			Queen Mary University of London,
			Mile End Road, London, E1 4NS,
			United Kingdom.}\\
		\vspace{6pt}

	\end{center}

	\vspace{12pt}
	
	\begin{center}
		\textbf{Abstract}
	\end{center}
	
	\vspace{4pt} {\small
		\noindent 
		We study four-point correlators in $\mathcal N=4$ super Yang--Mills theory with gauge group $SU(N)$ at strong coupling and large $N$. We consider the family $\langle \mathcal O_{1/4}\bar{\mathcal O}_{1/4}\bar{\mathcal O}_p\mathcal O_p\rangle$, where $\mathcal O_{1/4}$ is the lightest quarter-BPS operator and $\mathcal O_p$ is a single-particle half-BPS operator of dimension $p$. We compute these correlators by studying perturbations of the quarter-BPS solution obtained in~\cite{Ganchev:2025dzn}, which encode for the two-point function of  $\mathcal{O}_p$ in a coherent state containing ${\cal O}_{1/4}$. For the R-symmetry configuration we consider, the calculation reduces to a single scalar wave equation. We obtain explicit results in position space up to $p=5$ and propose a Mellin space formula for arbitrary $p$. The results involve the same space of functions appearing in the correlators  discussed in~\cite{Aprile:2025hlt}, in which the two quarter-BPS operators are replaced by half-BPS double-particle operators. We provide various checks of our gravity results and the dual CFT interpretation, in particular through the OPE where the two quarter-BPS states are close. From this analysis, we find further evidence of the vanishing in supergravity of the normalized three-point correlator $\langle \mathcal{O}_{1/4} \mathcal{O}_{1/4} \mathcal{O}_4\rangle$ at order-$1/N^3$, while the free-theory result is non-trivial at this order. This observable is thus one the simplest dynamical quantities in ${\cal N}=4$ SYM.}

	\vspace{1cm}

	\thispagestyle{empty}

	\vfill
	\vskip 5.mm
	\hrule width 5.cm
	\vskip 2.mm
	{
		\noindent {\scriptsize e-mails: stefano.giusto@ge.infn.it, ahouppe@phys.ethz.ch,   r.russo@qmul.ac.uk }
	}

	\setcounter{footnote}{0}
	\setcounter{page}{0}

	\baselineskip=17pt
	\parskip=5pt
	
	\newpage
	
	\setcounter{tocdepth}{2}
	\tableofcontents

	\baselineskip=15pt
	\parskip=3pt

	\section{Introduction}

	Holographic duality \cite{Maldacena:1997re,Gubser:1998bc,Witten:1998qj} provides a tool for computing correlators in a class of Conformal Field Theories (CFTs) in a strong-coupling expansion that is opposite and complementary to the standard perturbative approximation in terms of Feynman diagrams. In this context, supersymmetry plays a key role in constraining the general form of the correlators and their dependence on the coupling. Protected quantities are used both in allowing quantitative tests of the duality and in supplying the input data needed to constrain dynamical, i.e. coupling-dependent, observables. Hence, understanding the dependence of correlation functions on the coupling constant has become increasingly important. 

	It is not surprising that the best understood holographic correlators involve half-BPS operators. Within this class of states, the single-particle Chiral Primary Operators (CPO), $\mathcal{O}_p$, are dual to supergravity quanta in the bulk. In $\mathcal{N}=4$ $SU(N)$ Super Yang-Mills theory (SYM), they belong to the $[0,p,0]$ representation of the $SU(4)$ R-symmetry group and are represented by a linear combination of single-trace and multi-trace operators constructed to be orthogonal to all multi-traces \cite{Aprile:2020uxk}. Well-established non-renormalization theorems \cite{Eden:2001ec,Heslop:2001gp,Heslop:2003xu,Basu:2004nt,Baggio:2012rr} imply that two- and three-point functions of half-BPS (single or multi-particle) operators are protected. Their higher-point functions are generically dynamical but general consistency conditions such as crossing symmetry and the knowledge of protected data are in some cases sufficient to determine them: for example, in the supergravity approximation, general expressions have been obtained for four-point functions \cite{Rastelli:2016nze,Rastelli:2017udc} and proposed for five-point functions \cite{Fernandes:2025eqe} of arbitrary single-particle CPOs, and the six-point function has been computed for the lightest CPO, $\mathcal{O}_2$ \cite{Goncalves:2025jcg}.

	The results become increasingly sparse as the supersymmetry of the operators decreases. The next simplest problem is to study correlators with quarter-BPS operators which are in the $[q,p,q]$ representation of the $SU(4)$ R-symmetry group. Already for this case our understanding of both the protected and the dynamical quantities is quite incomplete. The study of such correlators was initiated in \cite{Bianchi:1999ge,Bianchi:2000hn,Ryzhov:2001bp,DHoker:2001jzy,DHoker:2003csh} and further extended more recently in \cite{Bissi:2021hjk,Bissi:2026awg}. These works exploit the symmetry of the theory to constrain the correlators with quarter-BPS operators and also study them in perturbation theory at small 't Hooft coupling. There is also a novelty on the bulk side: quarter-BPS operators do not correspond to single-particle excitations of supergravity fields, but are described by multi-particle bound states where each constituent is a supergraviton. Each particle preserves half of the supersymmetry but with only a quarter of the supercharges being common to all constituents.\footnote{A new complementary approach to study the anomalous dimensions of unprotected multi-trace states in the supergravity regime has been introduced recently in \cite{Fardelli:2026uah}, based on the construction of an effective Hamiltonian.}
	Then a natural way to obtain strongly-coupled information about correlators with quarter-BPS operators is to start from a higher point correlator among half-BPS single-particle states and then take an appropriate Operator Product Expansion (OPE) on some of the external states selecting the desired quarter-BPS contribution. This approach was used~\cite{Goncalves:2019znr} to obtain the first three-point correlators with two quarter-BPS states  at strong coupling (see also~\cite{Bissi:2021hjk} and, for examples of this approach in half-BPS case,~\cite{Aprile:2026uxe}). An alternative approach was taken in~\cite{Ganchev:2025dzn} where the authors applied to the quarter-BPS sector the technique developed for the half-BPS case in~\cite{Ceplak:2021wzz,Aprile:2024lwy,Aprile:2025hlt}: the idea is to consider a coherent superposition of multi-particle states, starting with single-particle excitations at linear order, which can be described on the bulk side by a smooth supergravity solution, and then expand any result obtained from such bulk solutions for small values of the coherent parameters. Intuitively this selects the contributions of external states with a fixed number of constituents. Thus an explicit supergravity solution can be used to represent up to two multi-particle states: the in and the out states in the correlator. The authors of~\cite{Ganchev:2025dzn} constructed an explicit quarter-BPS supergravity solution and studied its holographic interpretation following~\cite{Skenderis:2006uy,Giusto:2024trt,Turton:2025svk} to derive strongly coupled three-point correlators with two quarter-BPS states extending some of the results of~\cite{Goncalves:2019znr}.

        The main aim of this work is to generalize the gravity approach mentioned above to a class of dynamical holographic correlators containing two quarter-BPS operators and two half-BPS single particle operators. In particular we focus on the quarter-BPS operator $\mathcal{O}_{1/4}$ in the $[2,0,2]$ representation (see eq.~\eqref{eq:quarter-polarization}), which appears in the OPE of two $\mathcal{O}_2$'s. In general, the leading scalar contribution of $\mathcal{O}_2\times \mathcal{O}_2$ in the $[2,0,2]$ channel contains both $\mathcal{O}_{1/4}$ and a superdescendant of the Konishi operator, but this last state is non-protected and decouples in the strong coupling regime. Thus, in the supergravity approximation one has simply 
	\begin{equation}\label{eq:O2O2quarterOPE}
	(\mathcal{O}_2\times \mathcal{O}_2)|_{[2,0,2]}\sim \mathcal{O}_{1/4}\,.
	\end{equation}
	This observation suggests that the natural setting for the holographic description of the quarter-BPS state $\mathcal{O}_{1/4}$ is the consistent truncation of Type IIB supergravity on S$^5$ whose scalar sector includes only the 20 fields of the $[0,2,0]$ representation \cite{Cvetic:2000nc}. The authors of \cite{Ganchev:2025dzn} constructed a perturbative solution of this gauged supergravity around AdS$_5$ and identified the dual CFT state, in which $\mathcal{O}_{1/4}$ appears at quadratic order. We use this solution as the starting point for computing the connected contribution to the four-point functions $\langle \mathcal{O}_{1/4} \mathcal{O}_{1/4} \mathcal{O}_p \mathcal{O}_p \rangle$ for a specific R-symmetry configuration of the half-BPS operators and in the strong coupling, large $N$ regime of the CFT. We derive explicit position-space expressions for $p=2,3,4,5$ (although the computation can be straightforwardly extended to larger values of $p$) and provide a closed-form Mellin space formula for all values of $p$.
        The calculation starts from the supergravity solution dual to a coherent superposition of multi-particle states and extracts the four-point correlator from the boundary limit of the wavefunction describing the propagation of single-particle light states in this background. As discussed in the literature (see for example \cite{Giorgi:2026utk}) the supergravity picture applies to the ``heavy" regime where the particle number scales with the central charge in the large $N$ limit, while the correlators one would like to compute contain ``light" states with a small and fixed number of particles (two in our case). However, the extrapolation between these two different regimes has been shown to produce the correct ``connected" correlators\footnote{From the holographic point of view, this is the part of the correlators that is captured by connected tree-level Witten diagrams. At the same order in the $1/N$ expansion, the full correlators contain, in general, also disconnected loop contributions, which have to be computed by other means.} for half-BPS \cite{Ceplak:2021wzz,Turton:2024afd,Aprile:2024lwy,Aprile:2025hlt,Turton:2025cnn}, for non-supersymmetric \cite{Giorgi:2026utk} multi-particle states and when the single particle excitations are higher Kaluza-Klein modes~\cite{toapp1}. Hence, we are confident that the method can be reliably applied also to quarter-BPS correlators mentioned above. As we will see, a byproduct of this approach is that the results for the quarter BPS four-point correlators of this class is written, in position space, in terms of ladder integrals exactly as it happens for the correlators involving half-BPS multi-particle states~\cite{Aprile:2024lwy,Aprile:2025hlt,toapp1}. Actually, perhaps surprisingly, the contributions of transcendental weight higher than two are {\em identical} to those appearing in the correlator where the ${\cal O}_{1/4}$'s are substituted by $[{\cal O}_2]^2$'s. The difference between these correlators can be expressed entirely in terms of $D$-functions.

        We perform various consistency checks on our results for the correlators $\langle \mathcal{O}_{1/4} \mathcal{O}_{1/4} \mathcal{O}_p \mathcal{O}_p \rangle$. In particular we focus on the consistency of the OPE decomposition in the channel where the two quarter-BPS operators are close and exchange operators of dimension up to four. In doing so we extract some three-point couplings involving quarter-BPS operators. While the conformal dimensions of these operators are protected, the non-renormalization properties of their couplings are less clear. The authors of \cite{Baggio:2012rr} show that superconformal Ward identities imply the coupling independence of correlators containing one quarter-BPS and two half-BPS operators, but the same technique cannot be used to generalize this result to correlators involving more than one quarter-BPS operator. Couplings between two quarter-BPS and one half-BPS operator have been computed in the weak coupling expansion up to one loop (i.e. at order $g^2$) in \cite{DHoker:2001jzy} and shown to be protected at that order under quite general assumptions on the R-charges of the operators. Perturbative higher-loop results, however, are not available. An alternative approach employs superspace techniques to investigate the coupling constant dependence of correlators by analyzing their structure after the insertion of the chiral Lagrangian. 
		It was argued in \cite{Heslop:2001gp,Heslop:2003xu} that three-point functions of protected operators, including those involving two quarter-BPS operators and one CPO, are non-renormalized (see also the recent review in \cite{Bissi:2026awg}). This conclusion, however, conflicts with the holographic analysis of~\cite{Ganchev:2025dzn}, where, as mentioned, the authors performed non-trivial holographic checks of this correspondence by studying the three-point functions $\langle \mathcal{O}_{1/4} \mathcal{O}_{1/4} \mathcal{O}_p \rangle$ for $p=2,4$. For $p=2$, the three-point coupling is non-vanishing both in the free CFT and in supergravity, and the two results agree. For $p=4$, however, the correlator is non-trivial  at weak coupling but vanishes at the supergravity point. This latter result follows directly from the consistent truncation, which projects out all scalar single-particle operators outside the $[0,2,0]$ representation. 
        The same conclusion follows also from the results in \cite{Arutyunov:1999fb,Arutyunov:2000ima} with an equivalent supergravity argument: the five-point function\footnote{Note that this five-point function also vanishes in the free theory as a consequence of the near-extremality criterion of \cite{Aprile:2020uxk}. This is not inconsistent with the non-triviality of the free correlator $\langle \mathcal{O}_{1/4} \mathcal{O}_{1/4} \mathcal{O}_4 \rangle$ due to the contribution of the Konishi superdescendant at weak coupling.} $\langle \mathcal{O}_2 \mathcal{O}_2 \mathcal{O}_2 \mathcal{O}_2 \mathcal{O}_4\rangle$ vanishes in supergravity as a consequence of the consistent truncation; taking the OPE of the first and second pair of $\mathcal{O}_2$'s, projecting onto $[2,0,2]$ and using \eqref{eq:O2O2quarterOPE} implies the vanishing of $\langle \mathcal{O}_{1/4} \mathcal{O}_{1/4} \mathcal{O}_4 \rangle$ at strong coupling. 
	Hence, the correlator $\langle \mathcal{O}_{1/4} \mathcal{O}_{1/4} \mathcal{O}_4 \rangle$ presents a puzzle: the harmonic superspace analysis of \cite{Heslop:2001gp,Heslop:2003xu,Basu:2004nt} suggests it is protected, but this is in conflict with the results of \cite{Arutyunov:1999fb,Arutyunov:2000ima} and \cite{Ganchev:2025dzn}. Another motivation of the present article is to investigate this puzzle further, building on the picture of \cite{Ganchev:2025dzn} and providing additional checks on its consistency. 

        After reviewing in Section~\ref{sec:setup} the relevant CFT operators and the supergravity solution whose dual contains $\mathcal{O}_{1/4}$, we describe the holographic computation of the four-point correlator in Section~\ref{sec:holocorr}. In Section~\ref{sec:lightcorr}, this holographic result is mapped to a precise linear combination of CFT correlators, that represents the ``connected" part of the correlator captured by the classical supergravity computation. 
	In Section~\ref{sec:ope} we perform some OPE checks on the supergravity correlator and connect to the puzzle of the three-point coupling $\langle \mathcal{O}_{1/4} \mathcal{O}_{1/4} \mathcal{O}_4 \rangle$ discussed above. We focus in particular on the OPE channel in which one fuses together the two quarter-BPS and the two half-BPS operators. The first non-trivial exchanged operators have twist two and belong to the stress-tensor multiplet. Their three-point couplings are protected and are correctly reproduced by the OPE expansion of the supergravity correlator. At twist four the situation is richer, as there are five exchanged operators in the scalar sector, in different representations of $SU(4)$. Since we do not know the correlator in a generic R-symmetry configuration, we cannot disentangle the different representations by focusing on $\langle \mathcal{O}_{1/4} \mathcal{O}_{1/4} \mathcal{O}_p \mathcal{O}_p \rangle$ for a fixed $p$, but we can extract %
        useful information on the three-point couplings at twist four by comparing the correlators with $p=2,3,4$. In particular, we confirm that $\langle \mathcal{O}_{1/4} \mathcal{O}_{1/4} \mathcal{O}_4 \rangle$ vanishes in the supergravity approximation. These OPE checks constitute non-trivial evidence that our supergravity calculation correctly computes the dynamical four-point correlator with two quarter-BPS operators. Moreover, they support the holographic interpretation of~\cite{Ganchev:2025dzn} mapping the solution derived in that paper to a specific quarter-BPS state in ${\cal N}=4$ SYM. Three Appendices contain technical details on the space of functions in position space, the Mellin formulation of the result and the three point couplings relevant for the OPE decomposition at twist four mentioned above.

	\section{The setup}
	\label{sec:setup}
	\subsection{The CFT spectrum}
	\label{sec:spectrum}

	We review the relevant properties of the spectrum of $\mathcal{N} = 4$ Super-Yang-Mills with gauge group $SU(N)$, and introduce our notations for the operators.

	Half-BPS primary operators have protected integer dimensions $\Delta=p \geq 2$, and transform in the representation $[0,p,0]$ of the $SU(4)$ R-symmetry group. In particular, single-particle operators take the form
	\begin{equation}
		\hat O_p(x, y) = \Tr (y_I \phi^I(x))^p + \frac{1}{N} \text{(multi-traces)}
	\end{equation}
	where $\phi^I$ are the six real scalars of $\mathcal{N} = 4$ SYM, $x$ is a spacetime point in $\mathbb{R}^4$, and $y_I$ is a null six-dimensional polarization vector, $y_I y_I = 0$. The inclusion of multi-trace terms ensures that the single-particle operators are orthogonal to all multi-trace operators. An explicit construction of these terms can be found in \cite{Aprile:2020uxk}. For example, the lightest single-particle operators are
	\begin{align}
		\hat O_2(x, y) &= \Tr (y. \phi(x))^2 \,,\qquad 
		\hat O_3(x, y) = \Tr (y. \phi(x))^3 \,,
		\\ 
		\hat O_4(x, y) &= \Tr (y. \phi(x))^4 - \frac{2N^2 - 3}{N(N^2 + 1)} \qty[\Tr (y. \phi(x))^2]^2 \,. 
	\end{align}
	We define the unit-normalized single-particle operators as
	\begin{equation}
		O_p(x, y) \equiv C_p \hat O_p(x, y) \,,\qq{with} C_p^2 = \frac{1}{pN^{p}} \qty( 1 + \frac{p(p+2)(p^2 - 1)}{24 N^2} + O(N^{-4}) ) \,.
	\end{equation}
	With the standard normalization of the scalar fields, these operators satisfy
	\begin{equation}
		\corr{O_p(x_1, y_1) O_p(x_2, y_2) } = \qty(\frac{y_1.y_2}{\abs{x_1 - x_2}^{2}})^p\,.
	\end{equation}
	By convention, we use hatted symbols to define operators that are not unit-normalized, unhatted operators are unit-normalized unless stated otherwise. In what follows we use the polarizations
	\begin{equation}
		y_X = \frac{1}{\sqrt{2}}( 1 , i , 0 , 0 , 0 , 0) \,,\quad 
		y_Y = \frac{1}{\sqrt{2}}( 0 , 0 , 1 , i , 0 , 0) \,,\quad 
		y_Z = \frac{1}{\sqrt{2}}( 0 , 0 , 0 , 0 , 1 , i) \,,
	\end{equation}
	and we define the corresponding operator $\OX{p}(x) \equiv O_p(x, y_X) \,=\, C_p \Tr X^p + \dots\,$, and similarly for $\OY{p}$ and $\OZ{p}$. The three complex scalars $X, Y, Z$ are related to the real scalars $\phi_I$ through 
	\begin{equation}
		X = \frac{1}{\sqrt{2}} (\phi_1 + i \phi_2) \,,\quad Y = \frac{1}{\sqrt{2}} (\phi_3 + i \phi_4) \,,\quad Z = \frac{1}{\sqrt{2}} (\phi_5 + i \phi_6)\,.
	\end{equation}

	The theory also contains operators preserving fewer supersymmetries.  We will consider the lightest quarter-BPS operator, a double-trace operator of dimension $\Delta = 4$:
	\begin{equation}
		\hat O_{1/4} = \Tr X^2 \Tr Y^2 - (\Tr XY)^2 - \frac2{N} (\Tr XXYY - \Tr XYXY)\,.
		\label{eq:quarter-polarization}
	\end{equation}
	This operator belongs to the $[2,0,2]$ R-symmetry representation. In \cite{Ganchev:2025dzn}, it was shown that there exists a supergravity solution in which this operator appears alongside the following half-BPS operator:
	\begin{equation}
		\hat O_{1/2} = \Tr X^2 \Tr Y^2 + 2 (\Tr XY)^2 \,.
	\end{equation} 
	The corresponding unit-normalized operators are
	\begin{equation}
		\Oquarter = \frac{1}{\sqrt{6a(a-3)}} \hat O_{1/4} \,, \quad \Ohalf = \frac{1}{\sqrt{12a(a+2)}} \hat O_{1/2}\,
	\end{equation}
	where \begin{equation} a = N^2 - 1\,.\end{equation}

	The spacetime dependence of correlators is constrained by conformal symmetry. The functional form of three-point functions is completely fixed. For fixed R-symmetry polarizations, each correlator among scalar operators is therefore determined by a single coefficient, known as coupling or OPE coefficient. We fix the normalization such that:\footnote{Conventions differ across the literature. Some authors factor out polarization-dependent coefficients from \eqref{eq:ope_coeff}.}
	\begin{equation}
		\corr{O_1(x_1) O_2(x_2) O_3(x_3)} \equiv \frac{C_{O_1 O_2}^{O_3}}{x_{12}^{\Delta_1 + \Delta_2 - \Delta_3} x_{23}^{\Delta_2 + \Delta_3 - \Delta_1} x_{13}^{\Delta_1 + \Delta_3 - \Delta_2} } \,.
		\label{eq:ope_coeff}
	\end{equation}
	where $x_{ij} = x_i - x_j$ and $O_i$ are unit-normalized operators.

	Four-point functions, by contrast, depend on an arbitrary function of the conformal cross ratios
	\begin{equation}
		U = \frac{x_{12}^2 x_{34}^2}{x_{13}^2 x_{24}^2} \,,\qquad  V = \frac{x_{14}^2 x_{23}^2}{x_{13}^2 x_{24}^2}
	\end{equation}
	or equivalently on $z$ and $\bar z$, defined by
	\begin{equation}
		U = (1-z)(1-\bar z) \,,\qquad V = z \bar z \,.
	\end{equation}

	Our primary aim is to compute the following correlator in the supergravity regime
	\begin{equation}
		\corr{\Oquarter(0) \, \barOquarter(\infty) \, \barOZ{p}(1) \, \OZ{p}(z, \bar z)} \,.
		\label{eq:target_corr}
	\end{equation}
	The computation uses the fact that the operators dual to the axio-dilaton and its Kaluza–Klein modes are superdescendants of the single-particle chiral primaries. Indeed, one has $\lag_p \sim \bar Q^4 \OZ{p+2}$, where 
	\begin{equation}\label{eq:lagrp}
		\lag_{p} = \Tr(F^2 Z^{p} + \dots) \,
	\end{equation}
	is the operator dual to the Kaluza–Klein fluctuations of the axio-dilaton. It has protected dimension $\Delta = p+4$ and transforms in the representation $[0, p, 0]$. In practice, we will compute the holographic correlator $\corr{\Oquarter \barOquarter \bar{\lag}_{p-2} \lag_{p-2} }$ and relate it to \eqref{eq:target_corr} through a Ward identity.

	\subsection{The quarter-BPS geometry}

	In this section we summarize the construction of the quarter-BPS AdS bubble geometry, and its identification with a dual CFT state.
	The geometry is built in a consistent truncation of Type IIB supergravity on $S^5$. The truncated theory has gauge group $U(1)^3 \subset SO(6)$, inherited from the isometries of the five-sphere. After gauge fixing, the theory consists of a five-dimensional metric, three gauge fields $A_i$, and six scalars denoted as $\mu_i$ and $\lambda_i$ ($i=1,2,3$), respecting the condition $\mu_1 + \mu_2 + \mu_3 = 0$. It is convenient to organize the scalars in a $6\times6$ diagonal unimodular matrix:
	\begin{equation}
		T_{IJ} = \text{diag}(e^{-\mu_1+\lambda_1}, e^{-\mu_1-\lambda_1}, e^{-\mu_2+\lambda_2}, e^{-\mu_2-\lambda_2}, e^{-\mu_3+\lambda_3}, e^{-\mu_3-\lambda_3})\,.
	\end{equation}
	
	The solutions of this truncation uplift to exact solutions of Type IIB supergravity \cite{Liu:2007rv}. For our purposes, we only need the ten-dimensional metric, given by:
	\begin{equation}\label{eq:10Dmet}
		ds^2_{10} = \Delta^{1/2} ds_5^2 + \Delta^{-1/2} (T^{-1})_{IJ} D\zeta^I D\zeta^J \,,
	\end{equation}
	where $ds^2_5$ is the five-dimensional metric, $(\zeta^I)_{I=1 \dots 6}$ are Cartesian coordinates parametrizing the 5-sphere, and the warp factor is given by $\Delta = T_{IJ} \zeta^{I} \zeta^{J}$. The covariant derivative is expressed in terms of the gauge fields: $D \zeta^a = d\zeta^a + A_1 \epsilon_{ab} \zeta^b, \ (a,b=1,2)$, and similarly for the other pair of coordinates $(3,4)$ and $(5,6)$.

	Supersymmetric solutions of this theory were constructed in \cite{Liu:2007rv}. In \cite{Ganchev:2025dzn}, the quarter-BPS geometries were rewritten in terms of a new radial coordinate $\xi\in[0,1)$, in which they take the form:
	\begin{align}
		ds_5^2 &= - \frac{\omega_1^2}{1-\xi^2} dt^2 + \omega_0^2 \qty[\frac{d\xi^2}{(1-\xi^2)^2} + \frac{\xi^2}{1-\xi^2} \frac{\omega_1^2}{\omega_1^2 + \xi^2 (\omega_0^2 - \omega_1^2)} d\Omega_3^2] \,,
		\\
		A_1 &= \phi_1 dt \,,\quad A_2 = \phi_2 dt \,,\quad A_3 = dt \,,
	\end{align}
	where the fields $\omega_0, \omega_1, \phi_i, \lambda_i, \mu_i$ depend only on the radial coordinate $\xi$ and obey a set of differential equations given in section 3.4 of \cite{Ganchev:2025dzn}. Their perturbative solutions form a family of regular geometries parametrized by two amplitudes $\beta_1$ and $\beta_2$, corresponding to the value of the scalar fields at the center of space:
	\begin{equation}
		\lambda_1 \sim 2 \beta_1 + O(\xi^2) \,,\quad \lambda_2 \sim 2 \beta_2 + O(\xi^2) \,,\quad \lambda_3 = 0\,.
	\end{equation} 

	The dual CFT states were identified in \cite{Ganchev:2025dzn} to quadratic order in the amplitudes:
	\begin{equation}
		\begin{aligned}
			\hat O_H \ &=\ 1 - \frac12 \qty(\alpha_1 \Tr X^2 + \alpha_2 \Tr Y^2) + \frac1{8} \qty(\alpha_1^2 (\Tr X^2)^2 + \alpha_2^2 (\Tr Y^2)^2) \\
            &\qquad + \frac{1}{12} \alpha_1 \alpha_2 \qty(\hat O_{1/2} + 2 \hat O_{1/4})  + O(\alpha_1, \alpha_2)^3 \,,
		\end{aligned}
		\label{eq:heavy_state_q}
	\end{equation}
	where the parameters $\alpha_i$ are rescaled amplitude parameters, chosen so that the coefficients of $\Tr X^2$ and $\Tr Y^2$ in the heavy state receive no higher-order corrections. They are related to $\beta_1$ and $\beta_2$ by:
	\begin{equation}
		\alpha_1 = \beta_1 \qty(1 + \frac{1}{3}(\beta_1^2 + \beta_2^2) + \dots) \,,\quad \alpha_2 = \beta_2 \qty(1 + \frac{1}{3}(\beta_1^2 + \beta_2^2) + \dots) \,.
	\end{equation}
For the computation of the correlator \eqref{eq:target_corr} we will need the perturbative solution up to order $\alpha_1^2 \alpha_2^2$, which has been worked out in \cite{Ganchev:2025dzn}.

	\section{The holographic derivation of the HHLL correlator}
	\label{sec:holocorr}

	To extract the correlator $\corr{O_H O_H \bar{\lag}_{p-2} \lag_{p-2}}$, we follow the strategy used in previous studies in both AdS$_3$ and AdS$_5$ \cite{Bombini:2017sge,Aprile:2024lwy,Turton:2024afd,Aprile:2025hlt,Turton:2025cnn,Giorgi:2026utk}. We perturb the bubble geometry dual to the heavy state $O_H$ by turning on the dilaton field $\Phi$, whose harmonic components along S$^5$, $\Phi_{p-2}$, are dual to the light operators $\lag_{p-2}$. The linearized equation of motion of $\Phi$  is particularly simple:
	\begin{equation}\label{eq:phi10D}
		\Box_{10} \Phi = 0 \,,
	\end{equation}
	where $\Box_{10} = \frac{1}{\sqrt{\abs{g}}} \partial_\mu (\sqrt{\abs{g}} g^{\mu\nu} \partial_\nu)$ is the Laplacian of the 10D background metric \eqref{eq:10Dmet}. According to the usual holographic recipe, the boundary behaviour of the spherical harmonic $\Phi_{p-2}$ encodes the correlator $\corr{O_H O_H \lag_{p-2} \lag_{p-2}}$. We will then exploit a superconformal Ward identity to relate this to the correlator with chiral primaries $\corr{O_H O_H O_{p} O_{p}}$.

The background geometry is charged with respect to the R-symmetry generators $J_1$ and $J_2$, which correspond to rotations in the $(X,\bar{X})$ and $(Y,\bar{Y})$ planes and form the Cartan subalgebra of an $SO(4)$ subgroup of $SO(6)$. Hence, the equations for the $\Phi$ harmonics split into multiplets of this $SO(4)$, with members of the same multiplet forming a system of coupled equations. In particular, the modes with eigenvalues $(j_1, j_2)$ generically mix with modes $(j_1 \pm 2, j_2)$ and $(j_1, j_2 \pm 2)$. This shift by $2$ reflects the charges of the operators $\Tr X^2$ and $\Tr Y^2$ that enter the heavy state $O_H$. Unlike in the half-BPS case \cite{Aprile:2026uxe}, we have not found a simple way to decouple these equations beyond quadratic order in $\alpha_1$, $\alpha_2$.

The exceptions are the $SO(4)$-invariant harmonics $\Tr Z^p$ and $\Tr \bar{Z}^p$, that are neutral under these two R-charges ($j_1 = j_2 = 0$). Since the wave equation preserves both the total harmonic degree and $j_3$, and these two harmonics are the unique ones with $|j_3|=p$ at total degree $p$, they cannot mix with other harmonics. Hence, projecting the equation \eqref{eq:phi10D} onto these $SO(4)$-invariant modes leads to uncoupled equations. We will restrict our computation to these modes in this article. 

Denote the $SO(4)$-invariant harmonic with R-charge $J_3$ equal to $p-2$ by $\tilde{Y}_{p-2}$: it is dual to the Lagrangian operator \eqref{eq:lagrp} containing $Z^{p-2}$ and is an eigenfunction of the S$^5$ Laplacian with eigenvalue $-(p^2-4)$. The 10D equation for this harmonic can be reduced to AdS$_5$ by using the geometry of the internal S$^5$. A particularly simple case is the lowest dimensional one, $p=2$, which corresponds to an $SO(6)$-invariant harmonic, $\tilde{Y}_{0}$, whose equation is only sensitive to the AdS$_5$ part of the geometry.  The AdS$_5$  equation can be further reduced to an ODE with respect to the radial variable, $\xi$, by projecting onto the spherical harmonics of S$^3 \subset$ AdS$_5$, $Y_l$, and by Fourier-transforming with respect to time:
	\begin{equation}
		\Phi_{p-2} = \sum_{l=0}^{\infty} \int_{-\infty}^{\infty} \frac{d\omega}{2\pi} \,e^{i \omega t} \,Y_l(\psi)\, \phi_{\omega,l,p}(\xi) \,,
	\end{equation}
	where 
	\begin{equation}
		Y_l(\psi) = \frac{1}{\sqrt{2}\pi} \frac{\sin((l+1)\psi)}{\sin\psi} \,,
	\end{equation}
with $\psi\in[0,\pi]$ the polar angle of S$^3$.

Since the quarter-BPS background geometry is known perturbatively in the parameters $\alpha_1$ and $\alpha_2$, we construct and solve the radial ODE for $\phi_{\omega,l,p}(\xi)$ order by order. At each order considered, we find that a change of coordinate $\xi\to x$ and a rescaling of the wave function bring the equation to hypergeometric form:
\begin{equation}\label{eq:changehyper}
\xi= x^{\frac{1}{2}} \,(1+(1-x)f_1(x)) \quad,\quad \phi_{\omega,l,p}(\xi) = x^{\frac{l}{2}}(1-x)^{\frac{2-p}{2}} (1+ f_2(x))\,\hat{\phi}_{\omega,l,p}(x)\,,
\end{equation}
where both $f_1(x)$ and $f_2(x)$ are polynomials in $x$ at every order in $\alpha_1$, $\alpha_2$ and vanish for $\alpha_1=\alpha_2=0$. The range of the new radial coordinate $x$ remains $0 \leq x < 1$, with $x=1$ at the boundary. Requiring the wave function to be regular at the center of AdS, $x=0$, which is implied by the regularity of the background, selects the solution
\begin{equation}
\begin{aligned}
&\hat{\phi}_{\omega,l,p}(x) = {}_2F_1\left(\hat{a} ,\hat{b}, l+2;x \right)\,\quad \mathrm{with}\\
&\hat{a}(\omega,l,p)=\frac{l + \omega-p+2}{2}+\mathfrak{a}(\omega,l,p)\,,\quad \hat{b}(\omega,l,p)=  \frac{l - \omega-p+2}{2}-\mathfrak{a}(\omega,l,p)\,.
\end{aligned}
\end{equation}
The function $\mathfrak{a}(\omega,l,p)$ has a perturbative expansion in $\alpha_i^2$ ($i=1,2$), starting at quadratic order, and encodes the dynamical information of the correlator.  As in the half-BPS case \cite{Aprile:2026uxe,toapp1}, $\mathfrak{a}(\omega,l,p)$ is proportional to the combination:
	\begin{equation}
		D(\omega,l, p) = \frac{1}{16}(l-\omega-p+2)(l + \omega - p+2)(l - \omega + p)(l + \omega + p)\,,
		\label{eq:ward_mom}
	\end{equation}
	which will play an important role for the Ward identity relating $\lag_{p-2}$ and $O_p$.

The HHLL correlator can be extracted from the boundary limit, $x\to 1$, of the wave function. After introducing the Fefferman-Graham coordinate $\mathrm{w}$:
\begin{equation}\label{eq:FG}
		x \ =\ 1 - \gamma \mathrm{w}^2 + O(\mathrm{w}^4) \,,\quad \gamma = 1 + \frac{l(l+2) - \omega^2 - (p-2)^2}{2(\omega^2 - 1)} (\alpha_1^2 + \alpha_2^2) + O(\alpha_1, \alpha_2)^4 \,,
	\end{equation}
	one has
\begin{equation}
\phi_{\omega,l,p} \approx \mathrm{w}^{2-p} \,A(\omega,l,p) + \mathrm{w}^{p+2}\, B(\omega,l,p)\,.
\end{equation}
The connection coefficients $A$ and $B$ follow from the standard expansion of the hypergeometric function near $x \to 1$ \cite{Abramowitz:1964}
\begin{equation}
		\begin{aligned}
		{}_2F_1(\hat{a}, \hat{b}, \hat{a}+\hat{b}+p ; x) \ &=\ \frac{\Gamma(p) \Gamma(\hat{a}+\hat{b}+p)}{\Gamma(\hat{a}+p)\Gamma(\hat{b}+p)}\Bigl[ 1 + \dots  \\ 
		&\quad- \frac{(\hat{a})_p\, (\hat{b})_p}{p!(p-1)!} (x-1)^{p}\qty(H_{\hat{a}+p-1} + H_{\hat{b}+p-1}  + \dots) \Bigr]\,,
		\end{aligned}
	\end{equation}
	where $(x)_n$ is the Pochhammer symbol, $H_n$ is the analytically continued harmonic number
	\begin{equation}
	H_n = \sum_{k=1}^\infty \left(\frac{1}{k}-\frac{1}{k+n}\right)\,,
	\end{equation}
and the dots denote contributions that that yield contact terms in the correlator and will be systematically neglected.

The holographic correlator $\Phi_p^{(B)}(z,\bar{z}) \sim \corr{O_H O_H \lag_{p-2} \lag_{p-2}}$ in Fourier space is proportional to the ratio $(l+1) \frac{B}{A}$, where the factor $l+1$ comes from the Fourier decomposition of the delta function representing a source supported at $t=0$, $\psi=0$:
\begin{equation}
		\delta(t,\psi) = \sum_{l=0}^\infty \int_{-\infty}^\infty \frac{d\omega}{2\pi}\,e^{i\omega t} \,Y_l(\psi)\,\frac{l+1}{\sqrt{2} \pi}  \,.
	\end{equation}
Moving back to position space and performing the conformal transformation from the cylinder S$^3\times \mathbb{R}$ to flat space, with cross-ratio coordinates
 \begin{equation}
		z = e^{i(t + \psi)} \,, \quad \bar z  = e^{i(t-\psi)} \,,
	\end{equation}
one finds that the correlator is
\begin{equation}
		\Phi_p^{(B)}(z,\bar{z}) =  (z \bar z)^{-\frac{p+2}{2}} \sum_{l=0}^\infty \int_{-\infty}^{\infty} \frac{d\omega}{2 \pi i} \,\frac{l+1}{2} \, (z \bar z)^{\frac{\omega-l}{2}}\, \frac{z^{l+1} - \bar z^{l+1}}{z - \bar z}\,G(\omega, l, p)\,,
	\end{equation}
with
\begin{equation}\label{eq:Gcorr}
		G(\omega, l, p) =\frac{(-\gamma)^{p} \,(\hat{a})_p (\hat{b})_p}{(p-1)!(p-2)! \,p^2 (p^2-1)} \, \sum_{k=1}^\infty \qty(\frac{1}{k+\hat{a}+p-2}+\frac{1}{k+\hat{b}+p-2})\,,
	\end{equation}
	where $\gamma$ is the coefficient defined in \eqref{eq:FG}. Note that, for later convenience, we have shifted the argument of the harmonic number: $H_{\hat{a}+p-1}\to H_{\hat{a}+p-2}$ (and the same for $\hat{b}$); the two expressions are equivalent modulo contact terms thanks to the presence of the Pochhammer $(\hat{a})_p$. We have also determined the overall normalization in such a way that $\Phi_p^{(B)}= |1-z|^{-2(p+2)}$ when $\alpha_i=0$.

We now relate $\Phi_p^{(B)}$ to the chiral primary correlator $\corr{O_H \bar{O}_H \barOZ{p} \OZ{p} }$, which we denote by $\Psi_p^{(B)}$. For our choice of R-symmetry polarizations in which $O_H$ contains the scalars $X$ and $Y$ while $\OZ{p}$ contains $Z$, the superconformal Ward identity connecting $\Phi_p^{(B)}$ and $\Psi_p^{(B)}$ is the same as in the half-BPS case \cite{Chen:2026vml,Aprile:2026uxe}.  In Fourier space the Ward identity operator is the combination $D(\omega,l,p)$ defined in \eqref{eq:ward_mom}, so that one has
\begin{equation}
		\Psi_p^{(B)}(z,\bar{z}) = (z \bar{z})^{-\frac{p}{2}}\sum_{l=0}^\infty \int_{-\infty}^{\infty} \frac{d\omega}{2 \pi i} \,\frac{l+1}{2} \, (z \bar z)^{\frac{\omega-l}{2}}\, \frac{z^{l+1} - \bar z^{l+1}}{z - \bar z} H(\omega, l, p) \,,
		\label{eq:psiB}
	\end{equation}
	with
	\begin{equation}\label{eq:WIF}
	H (\omega, l, p) = p^2 (p^2-1)\,\frac{G(\omega, l, p)}{D(\omega, l, p)}\,,
	\end{equation}
where the normalization has again been determined such that $\Psi_p^{(B)} =|1-z|^{-2p}$ when $\alpha_i=0$. One can check that the factor $(-\gamma)^{p} \,(\hat{a})_p (\hat{b})_p$ in \eqref{eq:Gcorr} vanishes at every zero in $\omega \pm l$ of the function $D(\omega,l,p)$, order by order in $\alpha_i$, and thus division by $D$ introduces no additional poles. The poles of $H (\omega, l, p)$ are exclusively coming from the harmonic numbers $H_{\hat{a}+p-2}$ and $H_{\hat{b}+p-2}$. Note also that the shift of the argument of these harmonic numbers discussed above changes the correlator $\Psi_p^{(B)}$ by a term annihilated by the Ward identity operator. Such terms are left ambiguous by the supergravity computation, that only determines $\Phi_p^{(B)}$, and must instead be fixed by consistency with the CFT. We will show below that the choice made in \eqref{eq:psiB} is the unique one satisfying all the CFT constraints. 

In position space the relation \eqref{eq:WIF} translates into
\begin{equation}
		\Phi_p^{(B)} = \frac{1}{p^2(p^2-1)} \mathcal{D} \qty((z \bar z)^{-p+2} \mathcal{D}\qty((z \bar z)^{p-1} \Psi_p^{(B)})) \,\,
		\qq{with}
		\mathcal{D}f \equiv \frac{1}{z-\bar z}\partial_z \partial_{\bar z} [(z-\bar z) f].
		\label{eq:ward_op}
	\end{equation}

The Euclidean correlator, $\Psi_p^{(B)}(z,\bar{z})$, is obtained by applying the Feynman prescription to the integral over $\omega$ in \eqref{eq:psiB}. This implies that for $t>0$ one should include the residues at the negative poles, $\omega_k$, defined by the equation  
\begin{equation}
		\omega_k+l+p-2+2k+2\mathfrak{a}(\omega_k,l,p)=0 \quad (k\ge 1)\,,
	\end{equation}
	which can be solved perturbatively in $\alpha_i$. This leaves the sums over $l$ and $k$, which can be performed with the technique described in \cite{Aprile:2025hlt}.  The result can be written as a combination of sums of the type
	\begin{equation}
		I_{(s, p, q)}(t, \psi) = \sum_{l\in \mathbb{Z}} \sum_{k=1}^\infty \frac{l^{2p}}{(\abs{l} + 2k - s)^q} e^{-i(\abs{l} + 2k)t + i l \psi} \,, 
	\end{equation}
	that can be expressed in terms of polylogarithms of order $\leq q$. Note in particular that at the order $\alpha_1^2\alpha_2^2$, relevant to the quarter-BPS correlator, the $\mathrm{Li}_4$ and $\mathrm{Li}_3$ terms originate from products of the quadratic corrections to $\mathfrak{a}(\omega,l,p)$, which are the same as in the half-BPS solution. The corrections of order $\alpha_1^2\alpha_2^2$ of $\mathfrak{a}(\omega,l,p)$ only contribute terms of lower transcendentality. This implies that the correlators with double-particle half-BPS and quarter-BPS operators share the same terms of highest transcendentality.

	\section{The light quarter-BPS correlator}
	\label{sec:lightcorr}

	The holographic dictionary and the Ward identity lead to the following identification between the probe response at the boundary and the normalized CFT correlator:
	\begin{equation}
		\Psi_p^{(B)} = \frac{\corr{O_H(0) \bar O_H(\infty) \barOZ{p}(1) \OZ{p}(z, \bar z) }}{\corr{ O_H(0)  \bar O_H(\infty)}} \,.
		\label{eq:corr_heavy}
	\end{equation}

	We extract the quarter-BPS correlator \eqref{eq:target_corr} by expanding both sides of \eqref{eq:corr_heavy} in the parameters $\alpha_1$ and $\alpha_2$ and by using the CFT characterization of the heavy state $O_H$ \eqref{eq:heavy_state_q}. We use $[n_1,n_2]$ to denote the coefficient appearing at order $\alpha_1^{n_1} \alpha_2^{n_2}$ in the perturbative expansion. Because of R-charge conservation, both sides vanish when $n_1 + n_2$ is odd.
	
	At orders $\alpha_1^2$ and $\alpha_2^2$, the supergravity computation reproduces the single-particle correlator $\corr{\OX{2}  \barOX{2} \barOZ{p} \OZ{p}}$, whose tree-level expression is well known \cite{Rastelli:2017udc}. At orders $\alpha_1^4$ and $\alpha_2^4$, the computation is the same as in the half-BPS case, and one recovers the correlators with double-particle operators computed in \cite{Aprile:2025hlt,Aprile:2026uxe}:
	\begin{equation}
		\Psi_p^{(B)}[4,0] = 
		\frac{a(a - 2 )}{8 U^{p}}
		-\frac{a^2}{4} \corr{\OX{2} \barOX{2} \barOZ{p} \OZ{p}} + \frac{a(a+2)}{8} \corr{[\OX{2}]^2 [\barOX{2}]^2 \barOZ{p} \OZ{p}} \,,
		\label{eq:psi40}
	\end{equation}
where $[\OX{2}]^2$ denotes the normalised double-particle operator
\begin{equation}
[\OX{2}]^2 \equiv \frac{(\OX{2})^2}{\sqrt{2} \left(\frac{a+2}{a} \right)^{\frac{1}{2}}}\,;
\end{equation}
 because of the symmetry exchanging $X$ and $Y$, one has $\Psi_p^{(B)}[0,4] = \Psi_p^{(B)}[4,0]$.

	The new contributions appear at order $\alpha_1^2 \alpha_2^2$. At this order, the quarter-BPS correlator enters the right-hand side of \eqref{eq:corr_heavy}:
	\begin{equation}
		\begin{aligned}
			\Psi_p^{(B)}[2,2] &= 
			\frac{a(3a + 4 )}{12 U^{p}}
			-\frac{a^2}{4} \qty(\corr{\OX{2} \barOX{2} \OZ{p} \barOZ{p}} + \corr{\OY{2} \barOY{2} \barOZ{p} \OZ{p}}) 
			\\
			&\quad + \frac{a}{6}\sqrt{\frac{(a+2)(a-3)}{2}} \qty(\corr{\Oquarter \barOhalf \OZ{p} \barOZ{p}} + \corr{\Ohalf \barOquarter \barOZ{p} \OZ{p}}) 
			\\
			&\quad + \frac{a(2+a)}{12} \corr{\Ohalf \barOhalf \barOZ{p} \OZ{p}} + \frac{a(a-3)}{6} \corr{\Oquarter \barOquarter \barOZ{p} \OZ{p}}\,.
		\end{aligned}
		\label{eq:psi22}
	\end{equation}
	Note that the left-hand sides of \eqref{eq:psi40} and \eqref{eq:psi22} are the results of a classical supergravity computation and only the leading terms in the $a\to \infty$ limit, which are of order $a^0$, are physically meaningful. Hence, the $O(a^2)$ and $O(a)$ terms on the right-hand sides must cancel and the corrections of order $1/a$ have to be discarded. In particular, the cancellation of the terms of order $a^2$ is immediate after substituting the leading disconnected contributions to the correlators.
	
	Extracting the quarter-BPS correlator requires some simplifications. First, notice that the mixed correlators 
	$\corr{\Oquarter \barOhalf \barOZ{p} \OZ{p}}$
	and
	$\corr{\Ohalf \barOquarter \barOZ{p} \OZ{p}}$
	vanish by the R-symmetry subgroup rotating $X$ and $Y$: $\Oquarter$ and the $Z$ operators are singlets, whereas $\Ohalf$ belongs to a nontrivial representation. The same $SO(4)$ symmetry also implies that 
	\begin{align}
		\corr{\OX{2} \barOX{2} \barOZ{p} \OZ{p}} &= \corr{\OY{2} \barOY{2} \barOZ{p} \OZ{p}}\,,
		\\
		\corr{\Ohalf \barOhalf \barOZ{p} \OZ{p}} &=
		\corr{[\OX{2}]^2 [\barOX{2}]^2 \barOZ{p} \OZ{p}} \,.
		\label{eq:su4-eq}
	\end{align}
	
	Substituting these relations in \eqref{eq:psi40} and \eqref{eq:psi22}, one can express the following  combination of quarter-BPS and single-particle half-BPS correlator, in terms of the gravity data:
	\begin{align}\label{eq:Gp}
		G_p(z, \bar z) &\equiv \corr{\Oquarter \barOquarter \barOZ {p} \OZ{p}} - f \corr{\OX{2} \barOX{2} \barOZ{p} \OZ{p}} - \frac{1-f}{U^{p}}
		\\
		&=\frac{6}{a^2} \Psi_p^{(B)}[2,2] \,-\, \frac{4}{a^2} \Psi_p^{(B)}[4,0] + O(a^{-3})\,,
	\end{align}
	with $f = \frac{2a}{a-3}$. This equality holds in the supergravity regime, up to and including order $a^{-2}$. Note that the classical supergravity derivation alone does not separately determine the correlators with the quarter-BPS and the half-BPS operators at order $a^{-2}$. Rather, it determines the combination $G_p$ in \eqref{eq:Gp}, for which the one-loop contributions cancel, leaving only the terms corresponding to the connected tree-level Witten diagrams. It is possible to reconstruct the full quarter-BPS correlator at order $a^{-2}$ by using the one-loop result for the half-BPS single-particle four-point correlator $\corr{\OX{2} \barOX{2} \barOZ{p} \OZ{p}}$ \cite{Alday:2017xua,Aprile:2017bgs,Chester:2019pvm,Aprile:2019rep,Alday:2019nin}:
	\begin{equation}\label{eq:4.7}
		\begin{aligned}
			\corr{\Oquarter \barOquarter \barOZ {p} \OZ{p}} &= \frac{6}{a^2} \Psi_p^{(B)}[2,2] \,-\, \frac{4}{a^2} \Psi_p^{(B)}[4,0]
			+ \qty(2 + \frac{6}{a} + \frac{18}{a^2}) \corr{\OX{2} \barOX{2} \barOZ{p} \OZ{p}} \\&
			- \qty(1 + \frac{6}{a} + \frac{18}{a^2}) U^{-p} + O(a^{-3}) \,.
		\end{aligned}
	\end{equation}
	To keep the presentation self-contained, in what follows we focus on the combintation $G_p(z, \bar z)$.
	
	Define the reduced correlator $\mathcal{G}_p(z, \bar z)$ as
	\begin{equation}\label{eq:redcor}
		\mathcal{G}_p(z, \bar z) \equiv U^p G_p(z, \bar z) \,.
	\end{equation}
	The explicit expressions of $\mathcal{G}_p(z, \bar z)$ for $2 \leq p \leq 5$ can be found in the ancillary file. Schematically, it is given by
	\begin{equation}\label{eq:corrzzb}
		\begin{aligned}
			\mathcal{G}_p(z, \bar z) &= \frac{1}{a^2 (z-\bar z)^{7+2p}}
				\Big[ R_{1} \mathcal{P}_2
				+ (z-\bar z) R_2 (z \partial_z - \bar z \partial_{\bar z}) \mathcal{P}_2
				+ R_3 \mathcal{P}_1 \log V
				\\&\quad
				+ (z-\bar z) R_4 \log^2 V
				+ (z-\bar z) R_5 \log U \log V
					\\&\quad
				+ R_6 \mathcal{P}_1+ (z-\bar z) R_7 \log V
		+ (z-\bar z) R_8 \log U
				+ (z-\bar z)^3 R_9 \Big] \,,
		\end{aligned}
	\end{equation}
	where $\mathcal{P}_L(z, \bar z)$ are the ladder integrals, defined in Appendix~\ref{app:ladders-Dfunctions}, and $R_k$ are polynomials in $z$ and $\bar z$ with no overall factor of $z - \bar z$. Despite the apparent poles, we can verify that  $\mathcal{G}_p(z, \bar z)$ is regular as $z \to \bar z$. We also find that $G_p$ is regular as $z\to 0$, which is compatible with the fact that in this OPE limit of the quarter-BPS correlator, the operators exchanged have twist larger than $p+2$.
	Another immediate check is that the correlators are invariant under the exchange of the insertion points $3$ and $4$: this means that the reduced correlator satisfies $\mathcal{G}_p(z, \bar z) = \mathcal{G}_p(\frac{1}{z}, \frac{1}{\bar z})$.

	Although we do not have a closed-form expression for the quarter-BPS correlator with generic probe dimension $p$ in position space, we can propose a general formula in Mellin space. The Mellin transform of the correlator with half-BPS double-particle states, $\Psi_p^{(B)}[4,0]$, for arbitrary $p$ is given in \cite{Aprile:2026uxe}, so it is enough to consider the difference 
	\begin{align}
		F_p(z, \bar z) &\equiv \Psi_p^{(B)}[2,2] \,-\, 2 \Psi_p^{(B)}[4,0]
		\\*
		&= \frac{a(a-3)}{6} \qty(\corr{\Oquarter \barOquarter \barOZ{p} \OZ{p}} - \frac{a+2}{a-3} \corr{[\OX{2}]^2 [\barOX{2}]^2 \barOZ{p} \OZ{p}} + \frac{5}{(a-3)U^{p}}) \,.
		\label{eq:Fp4points}
	\end{align}
	We find that this quantity can be expressed purely in terms of D-functions (see Appendix~\ref{app:ladders-Dfunctions} for a definition): 	
	\begin{equation}\label{eq:Dfuncpart}
		\begin{aligned}
		F_p &= \frac{p}{36\Gamma(p-1)} \Big[8(11-4p) \bar D_{p+2,p,2,2} + 32 (p+1) v \bar D_{p+2,p+2,3,3}
		\\
		&\quad + 16(p+1)(1+v) \bar D_{p+2, p+2, 2, 4} + (p+1)(p-14)\bar D_{p+2,p,4,4} \Big] \,.
		\end{aligned}
	\end{equation}
	The derivation of this result can be found in Appendix~\ref{app:Fp}.
	Its origin clearly from the supergravity derivation of the correlator, as already mentioned at the end of Section~\ref{sec:holocorr}. The higher-transcendentality terms in the first two lines of \eqref{eq:corrzzb} arise solely from the terms of order $\alpha_1^2$ or $\alpha_2^2$ in the expansion of the hypergeometric parameter $\hat a$, and thus their contribution to $\Psi_p^{(B)}[2,2]$ is twice their contribution to $\Psi_p^{(B)}[4,0]$. The difference between the half-BPS and the quarter-BPS cases is instead encoded in the quartic terms in the expansion of $\hat a$, which contribute only terms of transcendental weight at most two, and can therefore be expressed in terms of D-functions. From the Witten diagram perspective, both the quarter-BPS and double-particle half-BPS correlators involve bulk-to-bulk exchange diagrams that cannot be reduced to contact diagrams. But these contributions cancel in the specific combination appearing in $F_p(z,\bar z)$, leaving a finite sum of contact D-functions.

	It is straightforward to rewrite \eqref{eq:Dfuncpart} in Mellin space:

	\begin{equation}
	F_p = \int \frac{ds\,dt}{(2\pi\,i)^2}\,U^{s+2-p}\,V^{t+1}\,\Gamma(-s)\,\Gamma(-s+p-2)\,\Gamma^2(-t)\,\Gamma^2(-u)\,M_p(s,t)\quad,\quad (s+t+u=-4)\,,
	\label{eq:mellin_convention}
	\end{equation}
	with
	\begin{equation}\label{eq:Mellp}
	M_p(s,t)= \frac{p}{36\,(p-2)!\,(t+1)(u+1)}  \left[(p+1)\big(4(p-14)-(p+2)(s+4)\big) -\frac{120}{s+1}\right].
	\end{equation}

	\section{OPE checks and supergravity couplings}
	\label{sec:ope}

The most detailed check of our supergravity results comes by considering the block decomposition of the reduced correlator $\mathcal{G}_p$ in the s-channel $z \to 1$, which corresponds to the OPEs\footnote{The standard kinematic prefactor for the block decomposition in this channel is $U^{-p}$ in our conformal frame, and is thus removed by the factor of $U^p$ in the definition
of $\mathcal G_p$. The identity contribution to the difference of the two correlators is then $1-f$, and is explicitly subtracted in $\mathcal G_p$.} of $\Oquarter\barOquarter$ and $\barOZ{p} \OZ{p}$:
	\begin{equation}
		\mathcal{G}_p(z, \bar z) = \sum_{O_{\tau, \ell, n}} \qty( C_{\Oquarter \barOquarter}^{O_{\tau, \ell, n}} - f \, C_{\OX{2} \barOX{2}}^{O_{\tau, \ell, n}}) C_{\barOZ{p} \OZ{p}}^{O_{\tau, \ell, n}} g_{\tau, \ell}(z, \bar z) \,.
		\label{eq:opeZ1}
	\end{equation}
	Here the sum runs over a diagonal basis of non-identity conformal primaries $O_{\tau, \ell, n}$ with spin $\ell$, twist $\tau = \Delta - \ell$, and additional labels $n$. The function $g_{\tau,\ell}$ is the conformal block, whose form has been computed in \cite{Dolan:2000ut}:
	\begin{gather}
		g_{\tau,\ell}(z,\bar z) =
		\frac{(1-z)(1-\bar z)}{\bar z-z}
		\left[ k_{\tau+2\ell}(1-z)\, k_{\tau-2}(1-\bar z)
		-
		k_{\tau+2\ell}(1-\bar z)\, k_{\tau-2}(1-z) \right],
		\\
		\text{with } k_\beta(x) = x^{\beta/2}\, {}_2F_1\left( \frac{\beta}{2},\frac{\beta}{2}; \beta;x \right).
	\end{gather}
	
	As we will see, this OPE involves a three-point coupling between two quarter-BPS operators and the single-particle half-BPS operator $\Osp$, whose value can be extracted from the supergravity result. Although all three operators have protected dimensions, we find that their coupling is not protected:
	\begin{equation}
		\eval{C_{\Oquarter\barOquarter}^{\Osp}}_{\text{sugra}} = O(a^{-5/2})\,,
		\qquad
		\eval{C_{\Oquarter\barOquarter}^{\Osp}}_{\text{free}} = \frac{2}{\sqrt{45}\,a^{3/2}}+O(a^{-5/2})\,.
		\label{eq:nonprotected_coupling}
	\end{equation}
	Thus the order-$a^{-3/2}$ contribution vanishes in the supergravity regime but is nonzero in the free theory. We will derive this result from the scalar twist-4 sector, after checking the protected twist-2 contribution.

	\subsection{The protected twist-2 check}

	Operators of higher twist contribute at higher powers of $(1-z)$ in \eqref{eq:opeZ1}, therefore the OPE expansion is naturally graded by twist and can be studied starting from the lowest-twist contributions. 
	Since the identity contribution has been subtracted from $\mathcal{G}_p$, the expansion begins at twist two.

	At twist $2$, only the stress-tensor supermultiplet is exchanged. The Konishi operator, which also contributes in the free theory, acquires an anomalous dimension and is lifted from the spectrum in supergravity. In terms of conformal primaries, the exchanged operators are the $SO(4)$-invariant scalar primary $\mathcal{O}_{2,0}$, the R-current $J$, and the stress-tensor $T$. Because of the polarizations of the operators, the R-current contribution vanishes, so the expansion has the form:
	\begin{equation}
	\begin{aligned}
		\mathcal{G}_p(z, \bar z) &= \qty( C_{\Oquarter \barOquarter}^{\mathcal{O}_{2,0}} - f\, C_{\OX{2} \barOX{2}}^{\mathcal{O}_{2,0}} ) 
		\, C_{\OZ{p} \barOZ{p}}^{\mathcal{O}_{2,0}} \, g_{2, 0}(z, \bar z)
		\\
		&\,+ \qty( C_{\Oquarter \barOquarter}^{T} - f\, C_{\OX{2} \barOX{2}}^{T})
		\, C_{\OZ{p} \barOZ{p}}^{T} \, g_{2, 2}(z, \bar z) + \dots \,.
	\end{aligned}
	\end{equation}

	The relevant three-point couplings are protected and can be computed in the free theory:
	\begin{align}
		C_{\Oquarter \barOquarter}^{\mathcal{O}_{2,0}} &= \sqrt{\frac{8}{3a}} \,,\qquad 
		C_{\OX{2} \barOX{2}}^{\mathcal{O}_{2,0}} = \sqrt{\frac{2}{3a}} \,,\qquad
		C_{\barOZ{p}\OZ{p}}^{\mathcal{O}_{2,0}} = -p\sqrt{\frac{2}{3a}} \,,
		\\
		C_{\Oquarter \barOquarter}^{T} &= -\frac{4}{\sqrt{90 a}} \,, \quad
		C_{\OX{2} \barOX{2}}^{T} = -\frac{2}{\sqrt{90 a}} \,, \quad
		C_{\barOZ{p} \OZ{p}}^{T} = -\frac{p}{\sqrt{90 a}} \,.
	\end{align}
	This gives a non-trivial prediction for the correlator:
	\begin{equation}
		\mathcal{G}_p(z, \bar z) = 
		\frac{12 p (1-\bar z^2 + 2 \bar z \log\bar z)}{a^2 (1-\bar z)^2} (1-z)
		+ O(1-z)^2 \,.
		\label{eq:twist2}
	\end{equation}
	We have verified that the correlators obtained from the gravity computation agree with this prediction, for $p=2,3,4,5$. Note that this check, along with the crossing symmetry and the regularity of the correlator as $z \to 0$, lifts the ambiguity due to the kernel of the Ward identity used in the supergravity computation.

	\subsection{Extracting the non-protecting coupling at twist 4}

	The three-point coupling in \eqref{eq:nonprotected_coupling} enters in the OPE expansion at twist 4. It cannot be isolated directly, because several operators contribute at the same leading order in the OPE. Indeed, infinite families of spinning operators enters the expansion, and the first step is to select the scalar sector\footnote{No new information comes by considering the higher spin exchanges.} by expanding around both $z=1$ and $\bar z = 1$. At leading order in this limit, only five $SO(4)$-invariant operators contribute:\footnote{An explicit description of these operators in terms of the free scalars can be found in the ancillary file.}
	\begin{itemize}[itemsep=0pt]
		\item Two half-BPS operators in the $[0, 4, 0]$ representation: the single-particle operator $\Osp$ appearing in \eqref{eq:nonprotected_coupling}, and a double-trace operator $\Odt$.
		\item One quarter-BPS operator $\Oqinv$ in the $[2,0,2]$ representation.
		\item One semi-short operator $\Osemi$ in the $[0,2,0]$ representation.
		\item One long operator $\Olong$ in the $[0,0,0]$ representation.
	\end{itemize}
	In the supergravity regime, the long operator $\Olong$ acquires an anomalous dimension $\Delta = 4 - \frac{16}{a} + O(a^{-2})$ \cite{Arutyunov:2000ku}, while the other operators have protected dimension 4. Therefore, after subtracting the full twist-2 blocks, the reduced correlator decomposes as:
	\begin{equation}
		\eval{\mathcal{G}_p(z, \bar z)}_{\tau = 4} = U^2 \qty[ H_p^{\text{short}} + H_p^{\text{long}} \qty(1 - \frac{8}{a} \log U + O(a^{-2}))] + \text{higher powers},
		\label{eq:twist4}
	\end{equation}
	where
	\begin{align}
		H_p^{\text{short}} &= \sum_{O \in \{ \Osp\!,\, \Odt\!,\, \Oqinv,\, \Osemi \}} \!\!\!\! \qty( C_{\Oquarter \barOquarter}^{O} - f \, C_{\OX{2} \barOX{2}}^{O}) C_{\OZ{p} \barOZ{p}}^{O}  \,,
		\label{eq:short_twist4}
		\\
		H_p^{\text{long}} &= \qty( C_{\Oquarter \barOquarter}^{\Olong} - f \, C_{\OX{2} \barOX{2}}^{\Olong} ) C_{\OZ{p} \barOZ{p}}^{\Olong}  \,.
		\label{eq:long_twist4}
	\end{align}

	To isolate the protected exchanges, we first determine the long contribution from its logarithmic dependence on $U$. At $p=2$, we find
		$H_{p=2}^{\text{long}} = -\frac{23}{15 a} + O(a^{-2})$.
	The three-point couplings appearing in \eqref{eq:long_twist4} that involve the single-particle chiral primaries have been computed up to one loop in \cite{Aprile:2017bgs}, and we have collected the relevant expressions in Appendix~\ref{app:ope_coeffs}. Substituting these in the OPE expansion determines the remaining quarter-BPS OPE coefficient, including its order-$1/a$ correction:
	\begin{equation}
		C_{\Oquarter \barOquarter}^{\Olong} = \sqrt{\frac{2}{5}} \qty(1 - \frac{17}{5a} + O(a^{-2})) \,.
		\label{eq:long_ope}
	\end{equation}

	We now turn to the short contributions \eqref{eq:short_twist4}, that can be obtained from the correlator after subtracting the long contributions. Most of the OPE data entering the OPE expansion is known, and has been collected in Appendix~\ref{app:ope_coeffs}. In particular, the supergravity couplings involving two quarter-BPS operators and one of the exchanged operators can be extracted up to order $1/a$
	from the disconnected contribution to the six-point function of CPOs $\corr{222222}$. They match with their free-theory value to that order:
	\begin{align}
		C_{\Oquarter \barOquarter}^{\Odt} &= \sqrt{\frac{2}{45}} \qty[1 - \frac{1}{a} + O(a^{-2})] \,,
		\\
		C_{\Oquarter \barOquarter}^{\Oqinv} &= \sqrt{\frac{2}{45}} \qty[1 - \frac{19}{2a} + O(a^{-2})] \,,
		\\
		C_{\Oquarter \barOquarter}^{\Osemi} &=\sqrt{\frac{2}{5}} \qty[1 - \frac{31}{6a} + O(a^{-2})] \,,
		\\
		C_{\Oquarter \barOquarter}^{\Osp} &= O(a^{-3/2}) \,.
	\end{align}
	Therefore the only unknown entering the short contribution is the order-$a^{-3/2}$ term in the expansion of the supergravity coupling $C_{\Oquarter \barOquarter}^{\Osp}$, which we denote by $c_{\mathrm{sugra}}$:
	\begin{equation}
		C_{\Oquarter\barOquarter}^{\Osp}
		= \frac{c_{\mathrm{sugra}}}{a^{3/2}}\,.
	\end{equation}
	The $p=2$ correlator is insensitive to $c_{\mathrm{sugra}}$, because it is multiplied by $C_{\OZ{2}\barOZ{2}}^{\Osp}=0$. Computing the short contribution using the CFT data, we find that it agrees with the supergravity result:
	\begin{equation}
		H_{p=2}^{\text{short}} = \frac{23}{15 a} + O(a^{-2}) \,.
	\end{equation}

	Determining $c_{\mathrm{sugra}}$ requires probes with dimension $p\geq3$. There is a substantive difference between the cases $p=2$ and $p \geq 3$, because the OPE coefficient with the long operator, $C_{\OZ{p} \barOZ{p}}^{\Olong}$, scales differently with the central charge: it is of order $1$ when $p=2$, but otherwise scales like $1/a$.
	When $p \geq 3$, we can therefore extract the short contribution to order $1/a^{2}$ from the supergravity result. We find
	\begin{align}
		H_{p=3}^{\text{short}} = \frac{152}{15 a^2}  \,,\quad
		H_{p=4}^{\text{short}} = \frac{52}{3 a^2}  \,,\quad
		H_{p=5}^{\text{short}} = \frac{238}{9 a^2}  \,,
		\label{eq:short_examples}
	\end{align}
	up to terns of order $O(a^{-3})$ that go beyond the supergravity approximation. 
	Meanwhile, for $p \geq 3$, the independent CFT at order $O(a^{-2})$ data give
	\begin{equation}
		\eval{H_{p}^{\text{short}}}_{\text{CFT}}\! = \frac{p}{a^2} \qty[\frac{43p + 23}{45} + \frac{c_{\mathrm{sugra}}}{\sqrt{5}}]  \,, \quad p \geq 3\,.
	\end{equation}
	Matching at $p=3$ fixes $c_{\mathrm{sugra}} =0$, and we obtain independent consistency checks at $p=4,5$. This establishes the result \eqref{eq:nonprotected_coupling} in the supergravity regime, i.e. at order $1/a^{3/2}$ and for infinite 't Hooft coupling, $\lambda\to \infty$:
	\begin{equation}
		\eval{C_{\Oquarter \barOquarter}^{\Osp}}_{\text{sugra}} = 0 \,,
	\end{equation}
	and thus confirms that this three-point coefficient is coupling-dependent.

	\section{Conclusion}

	In this paper we computed the tree-level supergravity contribution to $\langle \mathcal{O}_{1/4} \mathcal{O}_{1/4} \mathcal{O}_p \mathcal{O}_p \rangle$ in a specific R-symmetric configuration. %
        In particular, we obtained the position space expression of the correlator for $p=2,3,4,5$ and proposed a closed formula in Mellin space for generic $p$.
        From this result it is possible to reconstruct the full correlator at order $1/N^4$ by adding to our tree-level supergravity expressions a term proportional to the correlator to $\langle \mathcal{O}_{2} \mathcal{O}_{2} \mathcal{O}_p \mathcal{O}_p \rangle$, see~\eqref{eq:4.7}, including its one-loop contribution\footnote{For $p=2$ the supergravity contribution at one-loop is fully known~\cite{Aprile:2017bgs,Chester:2019pvm} and it is possible to generalise this analysis also for $p>2$ by using~\cite{Aprile:2019rep,Huang:2024rxr} and complementing it with information from the integrated correlators~\cite{Paul:2022piq} and the flat space limit, as argued in~\cite{Paul:2022piq,Aprile:2019rep}.}. %
        Our result passes several consistency checks: it can be written in the expected basis of ladder integrals, it has the correct symmetry under exchange of the two $\mathcal{O}_p$'s, and the right qualitative behavior in the various OPE limits. We perform, in particular, a detailed analysis of the $s$-channel ($z\to 1$), looking at the exchange of operators of twist up to four. This check is consistent with all the known values of the three-point couplings, both protected and non-protected, and also leads to some predictions on which we will comment below.     

	The correlator we compute here is the first known dynamical four-point correlator that contains quarter-BPS operators. This result encodes interesting information on a sector of $\mathcal{N}=4$ SYM that is still partially understood. A first consequence regards the three-point function $\langle \mathcal{O}_{1/4} \mathcal{O}_{1/4} \mathcal{O}_4  \rangle$, which we can extract from our study of the $z\to 1$ OPE. We find that this correlator vanishes in the supergravity limit which at tree-level is reliable up to, and including, the order $1/N^3$. This confirms the conclusion of \cite{Ganchev:2025dzn} and is also in agreement with the vanishing of the five-point function $\langle \mathcal{O}_2 \mathcal{O}_2 \mathcal{O}_2 \mathcal{O}_2 \mathcal{O}_4 \rangle$ pointed out in \cite{Arutyunov:1999fb,Arutyunov:2000ima} as a consequence of the consistent truncation. Since, instead, $\langle \mathcal{O}_{1/4} \mathcal{O}_{1/4} \mathcal{O}_4  \rangle$ is non-trivial in the free theory at order $1/N^3$, we must conclude that it is not a quantity protected by supersymmetry. Thus the correlator $\langle \mathcal{O}_{1/4} \mathcal{O}_{1/4} \mathcal{O}_4  \rangle$ is among the simplest non-protected observables in ${\cal N}=4$ SYM and it would certainly be interesting to study it in more detail by calculating the corrections both at weak and at strong coupling. This will help to understand how to reconcile our findings with the non-renormalization argument of \cite{Heslop:2001gp,Heslop:2003xu,Basu:2004nt}. We will report on these developments, including explicit results for the first non-trivial corrections to $\langle \mathcal{O}_{1/4} \mathcal{O}_{1/4} \mathcal{O}_4  \rangle$ at weak and strong coupling, in a separate work~\cite{toapp2}.

	A useful property of four-point correlators of half-BPS operators is the ``partial non-renormalization" theorem \cite{Eden:2000bk}, which makes it possible to write the dynamical part of the amplitude in terms of a reduced correlator and constrains its R-symmetry structure. On the contrary, the correlators $\langle \mathcal{O}_{1/4} \mathcal{O}_{1/4} \mathcal{O}_p \mathcal{O}_p \rangle$ are expected to have multiple independent R-symmetry components even for $p=2$. Here we focused on the particular R-symmetry configuration which is related to the axio-dilaton by a Ward Identity~\cite{Chen:2026vml}, but it should be possible to use the 10D supergravity equations to study the other R-symmetry components. Information about these other R-symmetry components would enable us to disentangle the various operators of twist four in the $z\to 1$ OPE. Then it would be straightforward to obtain new three-point coupling where all operators preserve less than half of the supersymmetries, such as for instance $\langle {\cal O}_{1/4} {\cal O}_{1/4} {\cal O}_{1/4}\rangle$.

        Going beyond $p=2$, one encounters a further complication when extending our approach to higher order S$^5$ harmonics that are not invariant under the $SO(4)$ rotations acting on the $X$, $Y$ scalars that make up the operator $\mathcal{O}_{1/4}$. In this more general setting, the analysis of the perturbations around the solution of~\cite{Ganchev:2025dzn} involves a system of {\em coupled equations} that mix different harmonics. In the half-BPS case, the system can be decoupled with a constant rotation of the wave function components~\cite{toapp1}. This simplification does not seem to extend to the quarter-BPS geometry and at the same time the Ward identity linking the correlator with the chiral primaries, $\mathcal{O}_p$, to that with the superdescendants, $\mathcal{L}_p$, is not known for general harmonics. It would be interesting to derive the general Ward identity, investigate whether the coupled problem can be solved with a more general technique, and determine the implications for the R-symmetry dependence of the correlators with quarter-BPS operators.

        Another interesting development is to study correlators with more general quarter-BPS operators extending the analysis of~\cite{Bissi:2026awg} beyond the next-to-extremal case. There exists a class of such operators in the $[2,2p,2]$ representation of the R-symmetry group which can be derived just from products of single particle operators with dimension 2. Thus these operators should be captured in supergravity by the consistent truncation exploited in the analysis of \cite{Ganchev:2025dzn} (and \cite{Arutyunov:1999fb,Arutyunov:2000ima}) providing an avenue for the quantitative study of dynamical four-point correlators involving two such more general quarter-BPS operators. We expect that the three-point fusion coefficient appearing in the OPE's of such correlators will be in general non-protected following the pattern we saw for $\langle \mathcal{O}_{1/4} \mathcal{O}_{1/4} \mathcal{O}_4  \rangle$.

\subsection*{Acknowledgements}

We would like to thank Francesco Aprile, Jo\~ao Vilas Boas and Congkao Wen for collaboration in closely related projects and for many illuminating discussions over the years. We would also like to thank Marco Bianchi, Agnese Bissi, Frank Coronado, Paul Heslop, and Hector Puerta Ramisa for discussions and explanations.
AI was used to check independently the consistency of our derivations and proofread this manuscript.
R.R.~is supported by the UK EPSRC grant EP/W019663/1, ``CFT and Gravity: Heavy States and Black Holes" and by the STFC Consolidated Grant No. ST/X00063X/1 and No. UKRI4238. No new data were generated or analyzed during this study.
A.H. is supported by a grant from the Swiss National Science Foundation, as
well as via the NCCR SwissMAP.

	\appendix

	\section{Ladder integrals and D-functions}
	\label{app:ladders-Dfunctions}

	We collect the definitions and conventions for the functions entering
	the position-space correlators.
	Following the conventions of \cite{Aprile:2024lwy}, the four-point ladder integrals are defined as
	\begin{equation}
		\mathcal P_n(z,\bar z)
		=
		\sum_{r=0}^{n}
		\frac{(-1)^r(2n-r)!}{n!\,(n-r)!\,r!}
		\log^r(z\bar z)
		\qty[\operatorname{Li}_{2n-r}(z)  -\operatorname{Li}_{2n-r}(\bar z)] \,,
		\qquad n\geq 1,
		\label{eq:ladder-definition}
	\end{equation}
	where $\operatorname{Li}_k$ denotes the classical polylogarithm.
	In particular, the first two ladders read
	\begin{align}
		\mathcal P_1(z,\bar z) &=
		2\qty[\operatorname{Li}_2(z)-\operatorname{Li}_2(\bar z)]
		+\log(z\bar z) \qty[\log(1-z)-\log(1-\bar z)],
		\\
		\mathcal P_2(z,\bar z) &=
		6\qty[\operatorname{Li}_4(z)-\operatorname{Li}_4(\bar z)]
		-3\log(z\bar z) \qty[\operatorname{Li}_3(z)-\operatorname{Li}_3(\bar z)]
		\notag\\*
		&\quad +\frac12\log^2(z\bar z) \qty[\operatorname{Li}_2(z)-\operatorname{Li}_2(\bar z)].
	\end{align}

	The four-point $D$-functions are scalar contact integrals in
	Euclidean AdS$_{d+1}$:
	\begin{equation}
		D_{\Delta_1\Delta_2\Delta_3\Delta_4}(x_i)
		=
		\int_0^\infty\frac{d\rho}{\rho^{d+1}}
		\int_{\mathbb R^d}d^d x\,
		\prod_{i=1}^{4}
		\left(
			\frac{\rho}{\rho^2+(x-x_i)^2}
		\right)^{\Delta_i}.
		\label{eq:bulk-D-definition}
	\end{equation}
	Writing $\Sigma=\frac12\sum_{i=1}^{4}\Delta_i$, the reduced functions
	$\bar D_{\Delta_1\Delta_2\Delta_3\Delta_4}(U,V)$ are normalized by
	\cite{Arutyunov:2002fh}:
	\begin{equation}
		D_{\Delta_1\Delta_2\Delta_3\Delta_4}(x_i)
		=
		\frac{\pi^{d/2}\Gamma(\Sigma-d/2)}
			{2\prod_{i=1}^{4}\Gamma(\Delta_i)}
		\frac{
			(x_{14}^{2})^{\Sigma-\Delta_1-\Delta_4}
			(x_{34}^{2})^{\Sigma-\Delta_3-\Delta_4}
		}{
			(x_{13}^{2})^{\Sigma-\Delta_4}
			(x_{24}^{2})^{\Delta_2}
		}
		\bar D_{\Delta_1\Delta_2\Delta_3\Delta_4}(U,V).
		\label{eq:Dbar-normalization}
	\end{equation}
	After extracting this prefactor, the $\bar D$-functions are independent
	of $d$.

	The first D-function is the one-loop ladder,
	\begin{equation}
		\bar D_{1111}(U,V)
		=
		\frac{\mathcal P_1(z,\bar z)}{z-\bar z}
		=
		\frac{
			2\left[
				\operatorname{Li}_2(z)-\operatorname{Li}_2(\bar z)
			\right]
			+\log(z\bar z)
			\left[\log(1-z)-\log(1-\bar z)\right]
		}{z-\bar z} \,,
		\label{eq:Dbar1111}
	\end{equation}
	and higher-weight functions can be generated by using differential relations that can be found in \cite{Arutyunov:2002fh}.

	\section{Derivation of the Mellin space expression for \texorpdfstring{$F_p$}{Fp}}
	\label{app:Fp}

	As discussed below \eqref{eq:Fp4points}, combining $F_p$ with the half-BPS double-particle result gives a Mellin-space expression for $G_p$ at arbitrary $p\geq 2$.

	In this Appendix we derive equation \eqref{eq:Dfuncpart} for general $p$. Recall that the holographic derivation starts from the wave equation of the dilaton field \eqref{eq:phi10D}. After projecting onto the harmonic of degree and charge $p-2$, the equation takes the form
	\begin{equation}
		\mathcal{L} [\Phi_{p-2}] = 0 \,,
	\end{equation}
	and we can expand both the differential operator and the dilaton field in the perturbation parameters:
	\begin{alignat}{5}
		\Phi_{p-2} &= \Phi_{p-2}^{[0]} &&+ (\alpha_1^2 + \alpha_2^2) \Phi_{p-2}^{[2]} &&+ (\alpha_1^4 + \alpha_2^4) \Phi_{p-2}^{[4]} &&+ \alpha_1^2 \alpha_2^2 \Phi_{p-2}^{[2,2]} &&+ O(\alpha_1, \alpha_2)^6\,,
		\\
		\mathcal{L} &= \mathcal{L}_0 &&+ (\alpha_1^2 + \alpha_2^2) \mathcal{L}_2 &&+ (\alpha_1^4 + \alpha_2^4) \mathcal{L}_4 &&+ \alpha_1^2\alpha_2^2 \mathcal{L}_{2,2} &&+ O(\alpha_1, \alpha_2)^6\,,
	\end{alignat}
	where $\mathcal{L}_0 = \Box_{AdS_5} - (p-2)(p+2)$ is the unperturbed wave operator and $\mathcal{L}_2, \mathcal{L}_{2,2},$ and $\mathcal{L}_4$ can be determined explicitly from the expansion of the supergravity background metric, \eqref{eq:10Dmet}. Focusing on the combination relevant for the computation of $F_p$, $\delta\Phi \equiv \Phi_{p-2}^{[2,2]} - 2\Phi_{p-2}^{[4]}$, we obtain
	\begin{equation}
		[\Box_{AdS_5} - (p-2)(p+2)] \delta\Phi = -\qty(\mathcal{L}_{2,2} - 2 \mathcal{L}_{4}) \Phi_{p-2}^{[0]} \,.
	\end{equation}
	The crucial observation is that the contributions proportional to $\mathcal{L}_2\Phi_{p-2}^{[2]}$ cancel in this combination: the term sourcing $\delta\Phi$ only involves the zeroth-order field. This allows us to compute the boundary response directly in position space, without solving the wave equation at second order.

	The solution for $\delta\Phi$ can be expressed as a convolution of its source with the Green function, known as the bulk-to-bulk propagator in $AdS_5$. Since we are interested only in the boundary response, we can take the boundary limit of this propagator, which reduces it to a bulk-to-boundary propagator. In our coordinate system, it is given by:
	\begin{equation}
		K_\Delta(x ; y_B) = \qty(\frac{\sqrt{1-\xi^2}}{2\qty(\cos(t - t_B) - \xi \, \vec{n}.\vec{n}_B)})^{\Delta}
	\end{equation}
	where $x=(\xi, t, \vec{n})$ are the coordinates of the bulk point and $y_B = (t_B, \vec{n}_B)$ are the coordinates of the point at the boundary. To make contact with the D-functions we actually need the flat-space propagator $K_\Delta(x ; z, \bar z)$, with Euclidean time $\tau=it$. Under the conformal map, the bulk-to-boundary propagator acquires an additional factor $e^{-\Delta\tau_B}$ \cite{Turton:2024afd}.

	The dilaton field is sourced at the boundary at $t_B = 0$, $\psi_B = 0$, and has dimension $\Delta=p+2$. Therefore the zeroth-order field is given by:
	\begin{equation}
		\Phi_{p-2}^{[0]} =K_{p+2}(x; 1) \,.
	\end{equation}
	We are interested in the response of $\delta\Phi$ at the boundary. Including proper normalization, we have
	\begin{equation}
		\delta \Phi_B (z, \bar z) =  \frac{p+1}{2\pi^2}\int_{AdS_5}d^5x \sqrt{g}\, K_{p+2}(x; z, \bar z) \qty(\mathcal{L}_{22} - 2 \mathcal{L}_{4})  K_{p+2}(x; 1) \,.
		\label{eq:diff_boundary}
	\end{equation}

	The integrand can be computed explicitly and expressed as a product of bulk-to-boundary propagators. Defining $q \equiv K_1(x; 0) K_1(x; \infty) = 1-\xi^2$, one has
	\begin{equation}
		\begin{aligned}
			&\qty(\mathcal{L}_{22} - 2 \mathcal{L}_{4})  K_{p+2}(x; 1)
			= 
			\frac{2}{9} q K_{p+2}(x; 1) \Big[ 9(5p-6)q^3 
			\\
			&\quad + (9p^2 - 283p + 310)q^2
			- (64p^2 - 218 p +316) q + 30 p (p-1) + 60
			\\
			&\quad + (p+2)(9q^2-64q+30)\qty{2(p+3) q K_2(x; 1) - (p+2) K_1(x; 1)(K_1(x; 0) + K_1(x; \infty)) }
			\Big]
		\end{aligned}
	\end{equation}
	Substituting this expression into \eqref{eq:diff_boundary}, the boundary value $\delta\Phi_B$ reduces to a sum of contact integrals, which can be expressed in terms of D-functions. Converting to Mellin space, using the conventions of \eqref{eq:mellin_convention}, the result takes the form:
	\begin{equation}
		M[\delta\Phi_B] = \frac{u^2 P_p(s, t)}{36(p+1)! (s+1)(s+2)(s+3)(t+1)^2} 
	\end{equation}
	where
	\begin{equation}
		\begin{aligned}
			P_p(s,t)
			&= (p+1)_2 (t+1)(1-u)
			\Big[120 + 64(p+3)(s+3)
			+ (p+3)_2(s+2)_2 \Big]
			\\
			&\quad + 4p \Big[60 + 252(p+1)(s+3)
			+ 57(p+1)_2(s+2)_2
			+ (p+1)_3(s+1)_3 \Big] \,,
		\end{aligned}
	\end{equation}
	and $(x)_n = \Gamma(x+n)/\Gamma(x)$ are Pochhammer symbols.
	
	Connecting the result above to the correlators requires going through the Ward identity  \eqref{eq:ward_op}. The action of the differential operator $\mathcal{D}$ on a Mellin polynomial is simple:
	\begin{equation}
		\mathcal{D} [U^s V^t] = s(s+t+1) U^{s-1} V^t + t(s+t+1) U^s V^{t-1} - s t U^{s-1} V^{t-1} \,.
	\end{equation}
	Using this rule, we apply the Ward identity operator to the Mellin representation of the right-hand side of \eqref{eq:Mellp}, and we recover exactly the Mellin amplitude $M[\delta\Phi_B]$ given above. We have thus established that the equation \eqref{eq:Dfuncpart} is correct up to an element of the kernel of the Ward identity, for general $p$. Crossing and the OPE constraints then lift the remaining ambiguity.

	\section{OPE coefficients in the gravity regime}
	\label{app:ope_coeffs}

	In this Appendix we collect the values of the protected three-point couplings that appear in the analysis of the twist-4 contributions to the quarter-BPS correlator, in Section~\ref{sec:ope}. Recall that these coefficients are normalized according to \eqref{eq:ope_coeff}:
	\begin{equation}
		\corr{O_1(x_1) O_2(x_2) O_3(x_3)} \equiv \frac{C_{O_1 O_2}^{O_3}}{x_{12}^{\Delta_1 + \Delta_2 - \Delta_3} x_{23}^{\Delta_2 + \Delta_3 - \Delta_1} x_{13}^{\Delta_1 + \Delta_3 - \Delta_2} } \,.
	\end{equation}
	where the operators $O_i$ are unit-normalized. The operators appearing in the lists below have been defined in Sections~\ref{sec:spectrum} and \ref{sec:ope}. 
	
	The OPE coefficients that involve two copies of the primary operator $\OX{2}$ with a short (or semishort) operator have been shown to be protected. Their value in the supergravity regime can therefore be computed via Wick contractions in the free limit:
	\begin{align}
		C_{\OX{2} \barOX{2}}^{\Osp} &= 0 \,,\qquad
		&&C_{\OZ{2} \barOZ{2}}^{\Osp} = 0 \,,
		\\
		C_{\OX{2} \barOX{2}}^{\Odt} &= \frac{1}{3} \sqrt{\frac{a+2}{10 a}} \,,\qquad
		&&C_{\OZ{2} \barOZ{2}}^{\Odt} = \sqrt{\frac{a+2}{10 a}} \,,
		\\
		C_{\OX{2} \barOX{2}}^{\Oqinv} &= \frac{1}{3} \sqrt{\frac{a-3}{10 a}} \,,\qquad
		&&C_{\OZ{2} \barOZ{2}}^{\Oqinv} = 2 \sqrt{\frac{a-3}{10 a}} \,,
		\\
		C_{\OX{2} \barOX{2}}^{\Osemi} &= \sqrt{\frac{3a+1}{30 a}} \,,\qquad
		&&C_{\OZ{2} \barOZ{2}}^{\Osemi} = -2\sqrt{\frac{3a+1}{30 a}} \,,
	\end{align}
	and, when $p>2$:
	\begin{align}
		C_{\OZ{p} \barOZ{p}}^{\Osp} &= \frac{p}{\sqrt{5a}}\qty(1 - \frac{p^3 + 7p - 36}{4a} + O(a^{-2})) \,,
		\\
		C_{\OZ{p} \barOZ{p}}^{\Odt} &= \frac{p(p-1)}{\sqrt{10} \,a} \qty(1 - \frac{1}{a} + O(a^{-2}))\,,
		\\
		C_{\OZ{p} \barOZ{p}}^{\Oqinv} &= -\frac{p(p+1)}{\sqrt{10} \,a}\qty(1 + \frac{3}{2a} + O(a^{-2}))\,,
		\\
		C_{\OZ{p} \barOZ{p}}^{\Osemi} &= -\frac{p(p-1)}{3\sqrt{10} \,a} \qty(1- \frac{1}{6a} + O(a^{-2}))\,.
	\end{align}
	and we recall that we have defined $a = N^2 - 1$.

	The couplings involving the quarter-BPS operator and a short (or semishort) operator can be computed to order $O(a^{-1})$ \cite{DHoker:2001jzy}, by projecting the disconnected six-point function of dimension-$2$ half-BPS operators. While they are found to agree with their value in the free theory, we make no assumption about protection at higher orders.
	\begin{align}
		C_{\Oquarter \barOquarter}^{\Odt} &= \sqrt{\frac{2}{45}} \qty[1 - \frac{1}{a} + O(a^{-2})] \,,
		\\
		C_{\Oquarter \barOquarter}^{\Oqinv} &= \sqrt{\frac{2}{45}} \qty[1 - \frac{19}{2a} + O(a^{-2})] \,,
		\\
		C_{\Oquarter \barOquarter}^{\Osemi} &=\sqrt{\frac{2}{5}} \qty[1 - \frac{31}{6a} + O(a^{-2})] \,.
	\end{align}
	Similarly, the OPE coefficient $C_{\Oquarter \barOquarter}^{\Osp}\!$ vanishes at tree-level, which is order $O(a^{-1/2})$ for this coefficient, and therefore
	\begin{equation}
		C_{\Oquarter \barOquarter}^{\Osp} = O(a^{-3/2}) \,.
	\end{equation}

	The analysis of Section \ref{sec:ope} also requires the OPE coefficients involving the long operator $\Olong$. These OPE coefficients have been extracted from the one-loop four point functions of half-BPS operators computed in the gravity regime, and their expressions can be found in \cite{Aprile:2017bgs,Aprile:2019rep}. One has:
	\begin{align}
		C_{\OZ{2} \barOZ{2}}^{\Olong} &=\, \frac{1}{\sqrt{10}} \qty(1 + \frac{19}{15a} + O(a^{-2})) \,, 
		\\
		C_{\OZ{p} \barOZ{p}}^{\Olong} &=\, \frac{p(p+1)(p+2)}{3\sqrt{10}(p-2)a} + O(a^{-2}) \,,\quad p\geq 3\,.
	\end{align}
	Finally, from large $N$ factorization, one also has:
	\begin{equation}
		C_{\Oquarter \barOquarter}^{\Olong} = \sqrt{\frac{2}{5}} + O(a^{-1}) \,.
	\end{equation}

	\begin{adjustwidth}{-1mm}{-1mm} %
		
		\bibliographystyle{utphys}
		
		\bibliography{papers.bib}
		
	\end{adjustwidth}
	\end{document}